\documentclass[10pt,a4paper,twocolumn]{article}
\usepackage[top=20mm,bottom=20mm,left=17mm,right=17mm,columnsep=7mm]{geometry}
\usepackage[T1]{fontenc}
\usepackage{lmodern,microtype,amsmath,amssymb,bm,booktabs,tabularx,array,graphicx}
\usepackage[font=small,labelfont=bf]{caption}
\usepackage[hidelinks]{hyperref}
\usepackage{enumitem,flushend}
\let\originalnormalsize\normalsize
\renewcommand{\normalsize}{\originalnormalsize\baselineskip=\dimexpr\baselineskip\relax plus .6pt minus .15pt\relax}
\renewcommand{\arraystretch}{1.13}
\newcommand{\RR}{\mathbb{R}}
\newcommand{\norm}[1]{\left\lVert #1\right\rVert_2}
\newcommand{\softmax}{\operatorname{softmax}}
\newcommand{\KL}{D_{\mathrm{KL}}}
\title{\bfseries TransLoopMPC: Model Predictive Control of Internal Computational Dynamics in Looped Transformers}
\author{\bfseries Athanasios Zeris\textsuperscript{\hyperlink{authorinfo}{*}}}
\date{}

\begin{document}
\twocolumn[{
\begin{@twocolumnfalse}
\maketitle
\begin{abstract}
Language models based on Transformers form predictions from internal representations that are refined through successive computational operations. Looped Transformers make this refinement explicit by reusing the same layers before selecting an output token. We investigate whether model predictive control (MPC) can guide this process during inference without retraining the language model. TransLoopMPC measures intermediate output distributions and changes in hidden representations, and uses an identified dynamical model to predict the effects of adjusting the attention and feed-forward residual gains. At each recurrent boundary, a constrained optimizer selects a sequence of gain adjustments, applies the first adjustment and repeats the calculation using new measurements. Experiments on the pretrained Ouro language model show that bounded variations in the gains influence subsequent computation and that the predictor captures part of this response. The controller adapts its decisions as computation progresses. Answer accuracy improves slightly over nominal inference in the evaluated samples, but a clear advantage over simpler control strategies is not established. Improvements in correct-answer probability on internal questions do not carry over to the external evaluation. The study establishes a framework for constrained predictive feedback within a pretrained looped Transformer and highlights the importance of predicting how control actions affect answer correctness.
\end{abstract}
\vspace{.6em}
\par\noindent\textbf{Nomenclature}\par\smallskip
\begingroup\footnotesize\renewcommand{\arraystretch}{1.02}
\begin{minipage}[t]{.49\textwidth}
\begin{tabularx}{\linewidth}[t]{@{}>{\raggedright\arraybackslash}p{.37\linewidth}>{\raggedright\arraybackslash}X@{}}
\toprule
Symbol & Meaning \\ \midrule
$k,r,L,R$ & Completed pass, pass being executed, layers per shared stack, total executed recurrent passes \\
$X_k,h_k$ & Full sequence representation (conceptual), normalized last-token readout \\
$\xi$ & Fixed inference context (token positions and attention mask) \\
$\theta,\ell_k,\pi_k$ & Unchanged pretrained parameters, logits, full-vocabulary probability vector \\
$\mathcal C,q_k,g$ & Four answer-token indices, normalized four-choice distribution, correct-answer index \\
$H_k,m_k,c_k,$ $D_k,\rho_k$ & Entropy, choice margin, choice mass, successive Kullback--Leibler (KL) divergence, relative hidden change \\
$y_k,z_k,\mu,S$ & Raw measured features, standardized state, training mean, diagonal scale matrix \\
$\alpha_r,\beta_r$ & Attention and feed-forward residual gains at pass $r$ \\
\bottomrule
\end{tabularx}
\end{minipage}
\hfill
\begin{minipage}[t]{.49\textwidth}
\begin{tabularx}{\linewidth}[t]{@{}>{\raggedright\arraybackslash}p{.37\linewidth}>{\raggedright\arraybackslash}X@{}}
\toprule
Symbol & Meaning \\ \midrule
$u_r=(\alpha_r,\beta_r)^\top$ & Manipulated input vector at pass $r$ \\
$v_r=(u_r-\bm 1)/0.1$ & Normalized gain deviation \\
$A_r,B_r,d_r$ & Identified transition matrices and affine offset for the transition ending at pass $r$ \\
$\varepsilon_r$ & Unmodelled prediction residual, not an estimated disturbance \\
$\Phi(r,k),\mathcal M_k$ & Surrogate transition product and finite-horizon input-influence matrix \\
$s_k,\hat p_k,p_\star$ & Correctness logit, proxy correctness probability, target ($0.90$) \\
$N_p,N_c,$ $\lambda_u,\lambda_{\Delta u}$ & Prediction and control horizons (in future passes), effort and movement penalties \\
LTV, LTI & Linear time-varying, linear time-invariant \\
nRMSE, AUROC, NLL & Training-scale normalized root mean square error, ROC area, negative log-likelihood \\
\bottomrule
\end{tabularx}
\end{minipage}
\endgroup
\vspace{.9em}
\end{@twocolumnfalse}}]
\begingroup
\renewcommand{\thefootnote}{*}
\footnotetext[1]{\hypertarget{authorinfo}{}\raggedright Independent Researcher, Athens, Greece.\\ Email: \mbox{\href{mailto:athzeris@gmail.com}{athzeris@gmail.com}}.\\ ORCID: \mbox{\href{https://orcid.org/0009-0002-6907-2400}{0009-0002-6907-2400}}.\\ Code repository (planned): \url{https://github.com/AthanasiosZeris/TransLoopMPC}.}
\endgroup
\section{Introduction}
Model predictive control (MPC) uses a dynamical model to solve a constrained finite-horizon optimization problem, applies the first selected input and solves the problem again using new measurements \cite{rawlings}. Feedback alone is not MPC: the controller must predict the consequences of candidate inputs, evaluate an objective and enforce the admissible input constraints. In a physical process, this occurs as time advances. In a looped neural network, an analogous sequence of decisions can take place as computation advances through repeated applications of a shared block.

Transformers were originally introduced as attention-based sequence models \cite{vaswani}. A looped Transformer reuses layers over depth, providing multiple intermediate representations for the same input sequence. Universal Transformers introduced recurrence over iterative transformations and adaptive computation \cite{universal}; recurrent-depth language models subsequently investigated additional latent computation at inference time \cite{geiping}. Ouro learns iterative computation during pretraining and supplies a suitable pretrained architecture for studying recurrent dynamics \cite{ouro}. Hyperloop Transformers use recurrence in a middle block with expanded residual connections \cite{hyperloop}. These works motivate the use of computational depth as a decision index. Recurrent depth is distinct from autoregressive time: repeated computations refine the representation of a prefix before the next token is selected.

In this study the Transformer is the controlled computational process, rather than a learned component of an external controller. The first recurrent pass is undisturbed. Intermediate output distributions and changes in hidden representations are then measured. The controller adjusts the magnitude of the attention and feed-forward residual contributions at the next pass. It does not choose the correct token directly, optimize using an answer key during inference, or modify pretrained weights.

The central question is whether a small empirical dynamical model can support repeated constrained optimization during a single forward pass. A second question, deliberately kept separate, is whether such feedback improves task performance beyond fixed interventions and shorter-horizon optimization. A system can respond to a control input and still fail to move toward the desired task outcome. In particular, increasing confidence in an incorrect answer is not an improvement in correctness.

The contributions of TransLoopMPC are:
\begin{enumerate}[leftmargin=*]
\item A control architecture operating during a single forward pass for a pretrained looped Transformer, with explicit recurrent boundaries, bounded two-input residual modulation and nominal-equivalence checks.
\item An identified five-dimensional affine linear time-varying (LTV) predictor, indexed by recurrent depth, with question-level training, validation and testing and independent multi-intervention verification that isolates gain effects from autonomous evolution.
\item A constrained finite-grid MPC policy using an online-computable correctness surrogate, with a shrinking prediction horizon and verified application of the selected gains inside the network.
\item A comparison against nominal inference, a fixed intervention, open-loop optimization and one-step feedback, including an external evaluation without further parameter adjustment that exposes the limited task-level advantage of the added horizon.
\end{enumerate}

\section{Related work and scope}
\subsection{Recurrent architecture, training and inference}
Recurrent computation in Transformers addresses a different architectural question from recurrent generation of explicit reasoning tokens. The Universal Transformer \cite{universal} and later recurrent-depth models \cite{geiping,ouro,hyperloop} investigate parameter sharing, adaptive depth and iterative latent processing. Pappone et al.\ \cite{twoscale} analyze recurrent latent changes and use their geometry to motivate exit decisions. Le et al.\ \cite{loopsurvey} organize looped Transformers along three interacting axes: architecture, training and inference. Their review distinguishes the number of unique layers from effective computational depth and separates prediction quality, executed computation and actual runtime efficiency. TransLoopMPC operates on the inference axis: the trained recurrent core and iteration count are retained, while the two residual contributions are adjusted online. Training and deployment costs must therefore be distinguished from the cost of the predictive controller.

Fu et al.\ \cite{flt} address instability during training of deeply looped Transformers, particularly gradient oscillations and growth of residual magnitudes. Their Fully Looped Transformer (FLT) makes the preceding loop output available to every layer. In later loops, attention injection uses this output as the query and the current representation as keys and values, reusing existing projections rather than adding trainable parameters. This changes how recurrent information enters the layers during training and inference. Their reported stable training through 12 loops supports the importance of recurrent information flow but is not a guarantee of inference-time stability, nor does the method solve a receding-horizon control problem. Their results also show that useful inference depth depends on the trained depth. In our study, the recurrent connectivity and all learned parameters of Ouro are preserved; the control action scales the normalized branch outputs before residual addition.

Shomali et al.\ \cite{loopmtp} propose LoopMTP, which addresses deterioration of previously correct predictions (latent overthinking) and repeated computation that provides little additional information. During training, they softly align the hidden states of later loops with embeddings of successive future tokens, and combine intermediate states using a learned token-dependent aggregation gate. This provides a forward-looking training signal and retains intermediate information. It differs from forecasting the consequences of candidate control actions at inference: LoopMTP supervises a trained representation using future-token targets, whereas TransLoopMPC predicts how the computational features will evolve under candidate gain adjustments that satisfy the prescribed constraints. We do not train a new recurrent backbone, predict additional future tokens, or aggregate states across passes. The deterioration of some correct predictions observed in Gate 03 motivates the present control question, without establishing that state overwriting is its cause.

\subsection{Adaptive stopping and internal feedback}
Ouro \cite{ouro} is especially relevant because its same shared layer stack produces a language-model readout after each loop. Its learned exit gate estimates an exit distribution and the Q-exit rule chooses a stopping depth from a cumulative probability threshold. The authors also evaluate a stopping heuristic based on successive hidden-state differences. In their base-model depth experiment, performance improves toward the four trained steps and generally degrades beyond them (their Section 5.3). This supports investigating a fixed four-pass execution depth rather than assuming that additional loops improve reasoning. Le et al.\ \cite{loopsurvey} (Appendix C.2) also discuss confidence margins, successive Kullback--Leibler (KL) divergence and hidden-state differences as stopping signals, and caution that neither confidence nor state stability guarantees correctness. Our choice margin, relative hidden change and KL measurements draw on this established diagnostic approach; the KL direction and normalization used here are explicitly defined in Section 4. In contrast to early exit, they serve as inputs to a controller that modifies subsequent computation rather than deciding whether to end it. We do not benchmark adaptive stopping or claim reduced numbers of recurrent passes. The review also documents fixed damping of repeated updates in training-free conversion and stability-oriented architectural constraints; these are related examples of shaping recurrence, not evidence that the present controller is unique.

Inference-time activation steering changes hidden representations without fine-tuning the base model. Turner et al.\ \cite{turner} use changes in activations to influence output properties. More directly related, Nguyen et al.\ \cite{pidsteering} develop proportional-integral-derivative feedback for activation steering, and Skifstad et al.\ \cite{lqrsteering} use layer-wise linearization and linear quadratic control to guide internal representations toward semantic targets. These studies establish that feedback and model-based optimal control of internal LLM representations are not unique to the present work. TransLoopMPC differs in its experimental setting and decision structure: shared recurrent passes are the control intervals, the actuators scale normalized attention and feed-forward branches, and a data-identified five-feature predictor is used with a bounded discrete, shrinking-horizon optimization of an estimated answer-correctness objective.

The direction of information flow also distinguishes the method from Transformer-based MPC. For example, Wu et al.\ \cite{transmpc} approximate an explicit MPC policy by a Transformer for an external controlled process. Earlier studies by the present author use Transformers to initialize the MPC optimizer for a multirotor carrying a suspended load \cite{zeris_payload} and for multirotor landing on a moving offshore deck \cite{zeris_landing}. A related study of deepwater well-control circulation \cite{zeris_drilling} uses supervisory MPC to coordinate physical inputs. These are examples of MPC applied to external physical processes; in the two multirotor studies, the Transformer assists the optimizer. Here the direction is reversed: the network itself is the controlled process, and MPC adjusts its internal computation rather than the motion of a vehicle or the pressure in a well. We make no priority claim for the use of control theory in language models, nor a claim of superiority over activation-steering or recurrent-training methods that were not evaluated in the present experiment.

\section{The computational plant and its inputs}
\subsection{Recurrent depth as the independent variable}
Let $X_0$ denote the embedded token sequence. For a given prompt, a conceptual full-state description is
\begin{equation}
 X_r=\mathcal F_{\theta,r}(X_{r-1},u_r;\xi),
 \quad r=1,\ldots,R,
 \label{eq:full}
\end{equation}
where $\xi$ denotes the fixed inference context: the information that remains unchanged during the recurrent passes for a given prompt. This includes the token positions in the sequence and the attention mask, which specifies which token positions each token may attend to (for causal attention, no future positions). The input $u_r$ is applied during the $r$th shared stack evaluation. The subscript $r$ permits architecture-dependent boundary operations. The $L$ layer modules are reused, not replaced by different trained copies. The theoretical notation $X_r$ is not the measured five-feature state; it refers to the full evolving sequence representation and any information needed to execute the next computation. No physical time variable or continuous-time approximation is required.

For Ouro-1.4B, $L=24$, $R=4$, hidden width is 2048, and the vocabulary size is 49,152. The loaded checkpoint contains 1,434,652,673 parameters. A nominal forward pass applies the same 24 modules four times, a total of 96 layer applications. The model revision is fixed throughout the experiments and recorded in the accompanying reproducibility manifest. All controlled experiments use four passes, with cache disabled and pretrained parameters unchanged in inference mode.

Three distinct computational quantities must not be confused: the number of layers in the shared stack ($L$), the number of completed recurrent passes ($k$, out of a prescribed $R$), and the number of token positions in the input context. At each pass the same input sequence representation is refined; a pass does not append another token or extend the context window. In the present four-pass configuration the total number of layer applications is $LR$, not the MPC prediction horizon. Table~\ref{tab:terminology} gives the terminology used here for readers from machine learning and control engineering.

\begin{table}[!htbp]
\centering
\caption{Distinction between network and control quantities.}
\label{tab:terminology}
\small
\begin{tabularx}{\linewidth}{@{}>{\raggedright\arraybackslash}p{.34\linewidth}>{\raggedright\arraybackslash}X@{}}
\toprule
Term & Meaning in this study \\ \midrule
Shared-stack depth $L$ & Number of distinct layers in the reused stack. \\
Recurrent depth $k$; total $R$ & Number of completed passes; total passes specified for inference. \\
Context length & Number of token positions in the input sequence, not a recurrent-pass count. \\
Control interval & One shared-stack application, from one recurrent boundary to the next. \\
Prediction horizon $N_p$ & Number of future passes predicted by the reduced-order model. \\
Control horizon $N_c$ & Number of future input moves parameterized independently in the optimization. \\
\bottomrule
\end{tabularx}
\end{table}

The internal recurrence of the Transformer provides the sequence of state transitions; it does not, by itself, implement MPC. The additional feedback controller measures the state at a pass boundary, predicts the consequences of candidate gain changes, solves a constrained problem and applies the next gain pair. Its predictions concern future computational states for the same prompt, not future generated tokens.

\subsection{Manipulated quantities and exact intervention location}
Let $a_{i,r}$ and $f_{i,r}$ denote the residual contributions of the attention and feed-forward sublayers, respectively, at layer $i$ and recurrent pass $r$. Both contributions include the corresponding output normalization of the pretrained architecture. The controlled residual additions are expressed as
\begin{align}
 X'_{i,r}&=X_{i-1,r}+\alpha_r a_{i,r}(X_{i-1,r}),\\
 X_{i,r}&=X'_{i,r}+\beta_r f_{i,r}(X'_{i,r}).
 \label{eq:gains}
\end{align}
The two scalar gains, $\alpha_r$ and $\beta_r$, regulate how strongly attention and feed-forward processing contribute to the evolving internal representation. They are applied after the corresponding root-mean-square (RMS) normalization and immediately before residual addition. In the Ouro implementation, \texttt{input\_layernorm\_2} and \texttt{post\_attention\_layernorm\_2} are the names of the RMS normalization modules applied to the attention and feed-forward outputs, respectively. PyTorch forward hooks multiply the outputs of these modules by the selected gains. Applying a gain at this location avoids its immediate attenuation by the branch normalization and preserves the original residual path, attention mechanism, normalization formula and pretrained parameters. The same two scalar gains are used for all 24 layers and all token positions in the corresponding pass. Multiplication is bypassed exactly when the gain is one. Thus, with
\begin{equation}
 \begin{gathered}
 u_r=\begin{bmatrix}\alpha_r&\beta_r\end{bmatrix}^{\top},\\
 u_1=\bm1,\quad u_r\in\{0.9,1,1.1\}^2.
 \end{gathered}
 \label{eq:inputs}
\end{equation}
unit gains recover the unmodified residual computations and the three later passes have nine possible actions each. There are no independent per-layer gain decisions. These inputs are intended as small, reversible changes in branch contributions, not as semantic steering directions. We use the term gain intervention for a deliberate adjustment away from unity.

\begin{figure*}[!t]
\centering\includegraphics[width=.87\textwidth]{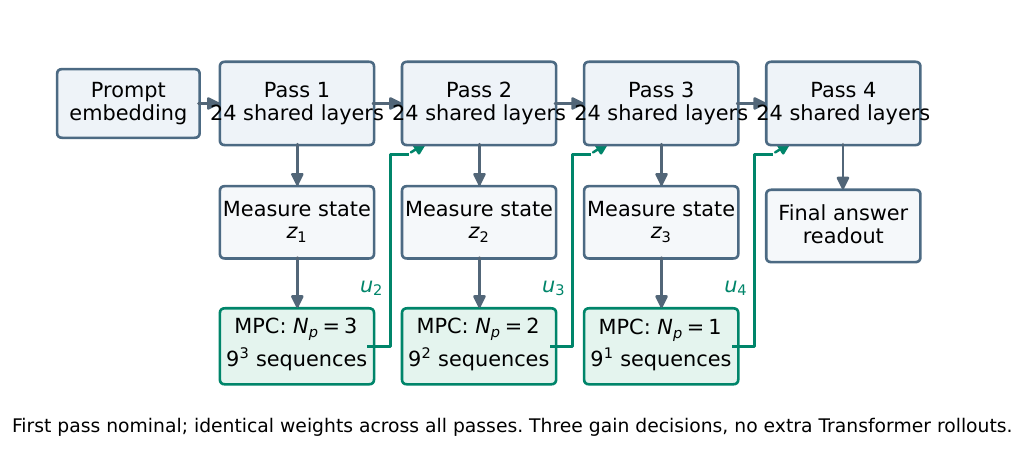}
\caption{TransLoopMPC within one forward pass. At each of the first three recurrent boundaries the measured state is used to calculate the next gain pair. The last readout supplies the final four-choice answer. The passes share the same trained layer parameters.}
\label{fig:architecture}
\end{figure*}
\subsection{Measurements at the end of each recurrent pass}
The controller needs information about the progress of the internal computation before deciding whether to increase or decrease the residual gains. At the end of each recurrent pass we therefore obtain two kinds of information: the internal representation of the last token of the prompt, and the model's current prediction for the next token. No new token is generated at this stage; we are reading intermediate predictions for the same prompt.

Let $h_k\in\RR^{2048}$ denote the normalized representation of the last prompt token after pass $k$. The pretrained language-model output head converts this representation into logits $\ell_k$, one score for each vocabulary token. Applying the softmax function converts those scores into probabilities, giving the full-vocabulary distribution $\pi_k=\softmax(\ell_k)$.

In the experiments the questions have four specified answer choices. Let $\mathcal C$ contain their four answer-token indices. To compare the options, we normalize their probabilities over these four tokens only:
\begin{equation}
 q_{k,j}=\frac{\exp(\ell_{k,\mathcal C_j})}{\sum_{a=1}^4\exp(\ell_{k,\mathcal C_a})},\quad j=1,\ldots,4.
 \label{eq:q}
\end{equation}
The predicted answer is the choice with the highest $q_{k,j}$. The normalized probabilities sum to one over the four options even when the model assigns substantial full-vocabulary probability to other tokens. We retain information about that distinction through the choice mass introduced in Section~4.1.

The controller knows which tokens represent the available choices, but not which choice is correct. The correct answer index $g$ is used only for offline fitting and subsequent evaluation. In particular, three quantities must be distinguished: the full-vocabulary probability of the correct token, the probability of that token conditional on the four choices ($q_{k,g}$), and the estimated probability that the model's predicted choice is correct. Only the last of these is used as the estimated correctness output for MPC; it is calculated from label-independent computational features, as described in Section~4.

The measurement is taken at the boundary between two consecutive applications of the shared layer stack. After the first pass, the controller computes the next gain pair from the available readings. The next pass then executes with those gains, and the procedure is repeated using the new readings. The original forward computation continues throughout this process; there is no need to rerun the model for each candidate control action. The recurrent boundary is verified against the normalized intermediate states returned by the original implementation.

\section{Computational measurands and reduced-order prediction}
\subsection{Computational features and their measurement}
A full-state dynamical model of the sequence representations is too large to identify from the available intervention dataset. We instead use five computational features, measured or calculated from the network without access to the known correct answer. Full-vocabulary entropy measures concentration of the next-token distribution:
\begin{equation}
 H_k=-\sum_{j=1}^{V}\pi_{k,j}\log\pi_{k,j}.
\end{equation}
The leading two probabilities of the restricted distribution, $q_{k,(1)}\geq q_{k,(2)}$, determine the choice margin $m_k=q_{k,(1)}-q_{k,(2)}$. The choice mass $c_k=\sum_{j\in\mathcal C}\pi_{k,j}$ distinguishes a concentrated four-choice distribution from a model that assigns substantial mass to tokens outside the choices. A large margin does not imply that the four letters account for most of the full-vocabulary probability.

The change between consecutive probability distributions is measured by the Kullback--Leibler (KL) divergence. The relative change in the internal representation is measured by a normalized Euclidean difference. These two quantities describe different aspects of the recurrent computation:
\begin{align}
 D_k&=\KL(\pi_k\|\pi_{k-1})
     =\sum_j\pi_{k,j}\log\frac{\pi_{k,j}}{\pi_{k-1,j}},\\
 \rho_k&=\frac{\norm{h_k-h_{k-1}}}{\max(\norm{h_{k-1}},10^{-12})}.
\end{align}
KL divergence measures how much the current distribution differs from the preceding one. It is zero for identical distributions and is not symmetric; the current probability distribution is the first argument. A decreasing value indicates that successive distributions are becoming more similar, not necessarily that the prediction is becoming more correct. The relative hidden-state variation refers to normalized boundary representations, not to the hidden trajectory of every token.

The measured vector and standardized state are
\begin{align}
 y_k&=[H_k,\ m_k,\ c_k,\ \log(1+\max(0,D_k)),\ \rho_k]^\top,\\
 z_k&=S^{-1}(y_k-\mu).
 \label{eq:z}
\end{align}
At $k=1$, the two previous-pass quantities are unavailable and are set to zero as explicit placeholders. $S$ contains the training-set population standard deviations with floor $10^{-8}$; $\mu$ is the training mean. Both are estimated using the distinct training readouts only. The five features are measured or calculated from outputs within the forward pass; they are not physical sensor signals. Although the measured vector is used as the state of a predictive model, it is not shown to be a sufficient Markov state of \eqref{eq:full}. It compresses the network and can hide information needed to predict the effect of actions.

\subsection{Input sensitivity and data collection}
For identification of a useful input-dependent predictor, the measured features must exhibit a detectable response to the inputs. The identification experiment therefore uses 60 prompts, 20 each from arithmetic, elementary factual questions and logical reasoning. For each prompt, the experiment evaluates a nominal schedule and each of the eight nonnominal gain pairs separately during recurrent passes $r=2,3,4$. A pulse is an intervention at just one pass, with other passes nominal. Each question yields 25 full histories, or 1500 forward calls and 6000 readouts overall. The first pass is always nominal, and all readouts preceding a pulse must equal those of the corresponding nominal call.

For each measured feature $f$ the two central finite differences are, schematically,
\begin{equation}
 \begin{aligned}
 \frac{\partial f}{\partial \alpha}&\approx\frac{f(1+\delta,1)-f(1-\delta,1)}{2\delta},\\
 \frac{\partial f}{\partial \beta}&\approx\frac{f(1,1+\delta)-f(1,1-\delta)}{2\delta}.
 \end{aligned}
\end{equation}
with $\delta=0.1$; combined perturbations also estimate mixed response. These are finite-amplitude local sensitivity measurements. They are not a proof of differentiability of a choice decision, rank controllability, or linear independence of the gain directions across prompts.

\subsection{Model identification and selection}
Define the normalized input $v_r=(u_r-\bm1)/0.1$. The prediction model describes the transition from the measured state after pass $r-1$ to the predicted state after pass $r$, under the input applied during pass $r$:
\begin{equation}
 \hat z_{r|r-1}=A_rz_{r-1}+B_rv_r+d_r,\qquad r=2,3,4,
 \label{eq:ltv}
\end{equation}
where $A_r\in\RR^{5\times5}$ describes the effect of the preceding measured state, $B_r\in\RR^{5\times2}$ describes the effect of the two gain deviations, and $d_r\in\RR^5$ is a fitted offset. This is a linear time-varying (LTV) state model with an affine offset: the matrices and offset may differ from one recurrent pass to the next. Here recurrent depth, rather than physical time, is the discrete independent variable. A linear time-invariant (LTI) variant uses the same coefficients for all pass transitions. The term linear applies to the empirical prediction model, not to the underlying Transformer. Autonomous prediction models (models without explicit dependence on the control inputs) set $B_r=0$ and identify the remaining coefficients without input terms. A persistence comparator predicts the last observed state unchanged. The affine offset is a fitted intercept and does not represent an estimate of an external disturbance.

For a given question, a gain intervention at a later recurrent pass does not affect the observations obtained before that intervention. These observations are therefore identical to those of the nominal computation at the same recurrent depth. To avoid counting identical observations more than once, transitions from intervention runs are excluded whenever the intervention occurs after the measured pass. The nominal transitions are retained. The resulting dataset contains 540, 1020 and 1500 transitions ending at passes 2, 3 and 4, respectively, totalling 3060. The question-level split is 36 training, 12 validation and 12 test prompts, stratified by category. The training set contains 1836 transitions; validation and test each contain 612. The validation and test questions are held out from fitting: none of their transition histories is used to estimate the state-model coefficients.

On each training subset $\mathcal I_r$, ridge regression minimizes
\begin{equation}
 \begin{aligned}
 \min_{A,B,d}\;&\sum_{i\in\mathcal I_r}
 \norm{z_{r,i}-Az_{r-1,i}-Bv_{r,i}-d}^{2}\\
 &+\lambda(\lVert A\rVert_F^2+\lVert B\rVert_F^2).
 \end{aligned}
 \label{eq:ridge}
\end{equation}
where the intercept is unpenalized and autonomous fits omit the input columns. The LTI variant pools all transitions. Candidate regularization values are $\lambda\in\{0.01,0.1,1,10,100\}$. Validation selects the smallest arithmetic mean of the one-step and recursively propagated final-readout normalized RMSE. The LTV controlled and LTV autonomous candidates are selected with $\lambda=0.01$ and $0.1$, respectively. After identification, the coefficients and scaling are kept unchanged. The predictor is not re-identified on the successive-adjustment or final feedback datasets.

The measured trajectory satisfies the following identity by definition of the prediction residual:
\begin{equation}
 z_r=A_rz_{r-1}+B_rv_r+d_r+\varepsilon_r.
 \label{eq:residual}
\end{equation}
The residual aggregates omitted computational information, nonlinearities and model mismatch. We have no separately identified disturbance channel, no disturbance observer and no bound on $\varepsilon_r$. For each question, the prompt and context are given initial conditions and fixed conditioning, rather than a time-varying external disturbance. The quality of the empirical predictor and its ability to generalize to other questions must therefore be assessed using intervention experiments on questions not used to fit the predictor.

\subsection{Correctness as an estimated performance output}
The desired output is a higher probability of a correct answer. Correctness is not measurable during unlabeled inference. We use a logistic surrogate fitted offline from observed states and binary correctness labels:
\begin{equation}
 \begin{aligned}
 s_k&=w^\top z_k+w_d(k-1)/3+b,\\
 \hat p_k&=\sigma(s_k)=\frac{1}{1+\exp(-s_k)}.
 \end{aligned}
 \label{eq:logistic}
\end{equation}
The extra feature indicates the readout depth; the first-pass placeholders therefore need not be interpreted as physical observations of zero variation. The logistic model uses an inverse regularization strength selected from $\{0.03,0.1,1,10\}$. Selection minimizes the mean squared difference between the estimated probabilities of correctness and the observed binary correctness outcomes (one for correct and zero for incorrect) on the validation dataset. This measure is known as the Brier score; smaller values indicate better probability predictions under this measure. A model using the choice margin and the same depth indicator provides a baseline. No prompt ID, category, correct-answer index, correct-answer probability or its negative log-likelihood is used as an estimator input. The estimator coefficients are kept unchanged along with the identified prediction model.

Equation~\eqref{eq:logistic} is a statistical estimate, not a measurement of whether the answer is correct. Its discrimination between correct and incorrect answers across questions does not establish that input changes which increase its output actually make an answer more likely to be true. The latter is a distinct, intervention-level prediction problem.

\section{Constrained model predictive control along recurrent depth}
\label{sec:mpc}
\subsection{Control system specification}
Table~\ref{tab:mpcspec} summarizes the implemented quantities in conventional control engineering terminology. The manipulated gains act on the recurrent dynamics rather than on the final answer tokens. At each decision boundary, the optimization compares admissible future input sequences, with the current measurement as the initial state of the prediction. The five measured features define a low-dimensional prediction model with direct online state initialization; no separate observer reconstructs the full hidden state. The estimate of correctness is a scalar performance output, whereas the true correctness is known only after comparison with an answer key. The controller does not use this key.

\begin{table*}[!t]
\centering
\caption{Implemented control system. Requirements that were not implemented are explicitly identified.}
\label{tab:mpcspec}
\small
\begin{tabularx}{\linewidth}{@{}p{.29\linewidth}X@{}}
\toprule
Control element & Specification \\ \midrule
Controlled process & Ouro-1.4B with unchanged weights, 24 shared layers, four recurrent passes. \\
Decision index & Completed recurrent pass $k$; one decision interval equals one shared-stack application. \\
Measurands & Entropy, four-choice margin, four-choice mass, successive KL divergence and relative last-token hidden change. \\
Predictor state & $z_k\in\RR^5$, standardized features; empirical affine LTV model. \\
Manipulated variables & $u_r=(\alpha_r,\beta_r)^\top$, attention and FFN residual gains. \\
Estimated controlled output & $\hat p_k=\sigma(s_k)$, estimated probability of a correct four-choice prediction. \\
Reference & $p_\star=0.90$, one-sided soft target; not a hard correctness requirement. \\
Constraints & Each gain belongs to $\{0.9,1,1.1\}$; first pass nominal; no explicit state or slew-rate constraint. \\
Horizons & $N_p(k)=N_c(k)=R-k$ ($R=4$): three, two then one controlled pass. \\
Objective & Penalize estimated score shortfall, gain deviation and changes in gain; extra weight at pass 4. \\
Optimizer & Exhaustive enumeration of the admissible finite grid. \\
Unmodelled effects & Prediction residual $\varepsilon_r$; no measured disturbance, disturbance observer or uncertainty set. \\
\bottomrule
\end{tabularx}
\end{table*}

\subsection{Constrained optimization problem}
The controller seeks an estimated correctness of at least $p_\star=0.90$, corresponding to reference logit $s_\star=\log(p_\star/(1-p_\star))=\log 9$. A predicted score above the reference incurs no tracking penalty: the purpose of the target is to penalize a shortfall while limiting unnecessary interventions, not to drive a more confident state downward. The reference is soft and does not guarantee correctness, calibration or satisfaction of a hard performance bound.

At measured depth $k$, use $N=4-k$ and compute predicted states from
\begin{align}
 \hat z_{k|k}&=z_k,\\
 \hat z_{r|k}&=A_r\hat z_{r-1|k}+B_r v_{r|k}+d_r,\\
 &\qquad r=k+1,\ldots,4.
\end{align}
Predicted scores $\hat s_{r|k}$ use \eqref{eq:logistic}. The applied previous input $v_k$ is available to the controller and initializes the movement penalty. The constrained discrete problem is
\begin{equation}
\begin{aligned}
 \min_{\{v_{r|k}\}}\;J_k={}&
 \sum_{r=k+1}^{4}\left[
 \omega_r e_{r|k}^{2}+\lambda_u\norm{v_{r|k}}^2\right.\\
 &\left. +\lambda_{\Delta u}\norm{v_{r|k}-v_{r-1|k}}^2\right],\\
 & e_{r|k}=\max\left(0,\frac{s_\star-\hat s_{r|k}}{4}\right),\\
 & v_{r|k}\in\{-1,0,1\}^2,\quad v_{k|k}=v_k.
\end{aligned}
\label{eq:mpc}
\end{equation}
Here $e_{r|k}$ is the predicted reference shortfall, $\omega_r=1$ for $r<4$, $\omega_4=2$, $\lambda_u=0.02$ and $\lambda_{\Delta u}=0.01$. The number 4 in the denominator of the tracking term is a score scale, not a horizon. These coefficients were specified for the pilot and held fixed for Gate 07. They are not claimed to be optimal. The hard constraints restrict each normalized gain deviation to the discrete set and fix the first pass at nominal gain. The prediction equation is an equality constraint. The reference shortfall, magnitude and movement terms are soft penalties, not hard output, state or rate limits. The optimizer does not impose a safety constraint or require the estimated probability to exceed the target.

The previous normalized gain $v_k$ is retained for the movement cost. In this sense the controller's decision state is $(z_k,v_k)$ at the known depth $k$, even though only $z_k$ is propagated by the five-dimensional predictor. The hard grid bounds each branch deviation to $0.1$ from nominal and consequently bounds the largest absolute gain change between successive actions to $0.2$; there is no narrower, independently specified rate limit.

\subsection{Finite-horizon input influence and the role of feedback}
The identified affine dynamics permit a useful interpretation without introducing a different controller. Define $\Phi(r,k)=A_r A_{r-1}\cdots A_{k+1}$ for $r>k$ and $\Phi(k,k)=I$. On recursively propagating the predictor,
\begin{equation}
 \hat z_{r|k}=\Phi(r,k)z_k+
 \sum_{j=k+1}^{r}\Phi(r,j)(B_jv_{j|k}+d_j).
 \label{eq:expand}
\end{equation}
The separate terms describe the predicted evolution from the measured state, the predicted gain effects, and the affine offsets. For two candidate input sequences from the same measured origin, the initial-state and offset terms cancel in their difference. At the final pass, the linear map from stacked gain deviations to predicted state difference contains the block columns
\begin{equation}
 \begin{gathered}
 \mathcal M_k=
 \begin{bmatrix}
 \Phi(4,k+1)B_{k+1}&\cdots&B_4
 \end{bmatrix},\\
 \mathcal M_k\in\RR^{5\times 2(4-k)}.
 \end{gathered}
 \label{eq:influence}
\end{equation}
Its rank is at most $\min(5,2(4-k))$, hence at most 5, 4 and 2 at the three decision boundaries. These are dimension bounds, not evaluated ranks. The discrete input grid further restricts the reachable predicted states to a finite set. Even full row rank in the unconstrained surrogate would not establish arbitrary state reachability on this grid or controllability of the original Transformer.

An objective that simply maximized the predicted final logit $\hat s_{4|k}$ over a fixed input grid could rank the candidates independently of $z_k$: by \eqref{eq:expand}, their score differences depend only on their gain differences. A strictly increasing transformation such as the sigmoid would preserve this ranking. In contrast, the penalty in \eqref{eq:mpc} depends on the distance from a soft reference, on predicted scores at intermediate passes, and on effort and movement. For example, when a predicted trajectory already exceeds the target, further increasing its score incurs no tracking benefit; a smaller input may then be preferable. This makes a state-dependent trade-off possible rather than merely selecting the maximum-score sequence. The later control-sequence updates in Section~\ref{sec:replanning} test whether online measurements actually change selected inputs; they do not prove that the selected inputs improve true correctness.

\subsection{Prediction horizon and optimization method}
\paragraph{Recurrent depth and prediction horizon.}
At the end of pass $k$ the measured state is $z_k$, and $R-k$ further passes are available. The next control input affects the transition to pass $k+1$. The total executed depth $R$ is specified by the inference configuration; the horizon is a controller design parameter bounded by the remaining computation. In this experiment we optimize an independent gain pair at every remaining pass, hence
\begin{equation}
 N_p(k)=N_c(k)=R-k,\qquad k=1,\ldots,R.
 \label{eq:horizons}
\end{equation}
The first pass uses unit gains ($\alpha_1=\beta_1=1$), so the pretrained Transformer performs its original, unmodified computation. The first control decision is then made using the measurements obtained at the end of that pass. Thus, for $R=4$, the controller first looks ahead three passes, then two and then one. At the final readout there is no further optimization; the answer is selected. Table~\ref{tab:horizon} relates these horizons to the candidate search size.

This differs from conventional MPC in, for example, a hydraulic process: there a measured pressure may initialize a prediction over future sampling intervals, and the controller adjusts pump or valve inputs. Here the measured quantities are computational features, the adjustable inputs are residual gains, and the independent variable is recurrent depth rather than physical time. A control interval does not imply a constant duration in seconds. In an ongoing physical process the prediction horizon is often kept constant while its endpoint advances; our fixed-depth inference has a predetermined endpoint, so it uses a \emph{shrinking-horizon} implementation of the receding-horizon principle.

\paragraph{Independent horizon selection.}
In general the prediction horizon need not include all remaining passes. One possible design is
\begin{align}
 N_p(k)&=\min(\overline N_p,R-k),\\
 0&\leq N_c(k)\leq N_p(k),
 \label{eq:generalhorizon}
\end{align}
where $\overline N_p$ is a selected positive maximum lookahead and, when $k<R$, at least one move is optimized. If the control horizon is shorter than the prediction horizon, a rule for the remaining inputs (such as holding the last optimized move) must also be specified. As a hypothetical example, a network executing eight passes could use a one-pass, two-pass, four-pass or seven-pass initial lookahead without changing its execution depth. Such designs are not tested here and would require a prediction model valid over the chosen depth. The one-step feedback comparator (also called greedy) uses a one-pass prediction and control horizon with repeated feedback; the actual MPC uses the full remaining depth. Neither policy changes the total number of recurrent passes. This comparison therefore tests the value of multi-pass prediction, not additional Transformer computation or adaptive stopping.

Every candidate sequence uses only the reduced-order model, and the finite nonempty grid includes the all-nominal sequence at each decision. Provided the candidate costs are finite, an admissible minimizer exists. This is feasibility with respect to the input grid, not a guarantee of reference attainment, state safety or robust feasibility.
\begin{table}[!htbp]
\centering\caption{Horizon configuration and size of the discrete search.}
\label{tab:horizon}
\begin{tabular}{@{}cccc@{}}
\toprule
$k$ & $N_p$ & $N_c$ & Sequences \\
\midrule
1 & 3 & 3 & $9^3=729$\\
2 & 2 & 2 & $9^2=81$\\
3 & 1 & 1 & $9^1=9$\\
4 & 0 & 0 & No decision\\
\bottomrule
\end{tabular}
\end{table}

The optimizer exhaustively evaluates each candidate over the small LTV model. The selected candidate is the first in a deterministic grid ordering among costs no more than $10^{-12}$ above the minimum (effort-based ordering with the zero action first). This solves the finite-grid problem to the stated numerical tie tolerance; it is not a continuous quadratic program or a claim of global optimality over arbitrary real-valued gains. Critically, prediction uses matrix multiplication and the logistic-score model, not an additional neural-model forward call.

At each boundary, the controller applies
\begin{equation}
 u_{k+1}=\bm1+0.1v_{k+1|k}^{\star},
\end{equation}
discards the unexecuted remainder, measures the following boundary and solves the shorter problem. The previous applied gain is retained for the movement cost. The decision log records the measured state, candidate optimum, predicted trajectory and the next actual gain.

\subsection{Controllers for comparison}
Five policies are evaluated with identical prompt, checkpoint, label readout and four-pass execution:
\begin{table}[!htbp]
\centering\caption{Comparison policies. The fixed gain sequence is selected from Gate 05C before the closed-loop evaluation and is the same for every question.}
\label{tab:policies}
\begin{tabularx}{\linewidth}{@{}lX@{}}
\toprule
Policy & Decision rule \\ \midrule
Nominal & All four gain pairs equal $(1,1)$.\\
Fixed & Passes $2,3,4$: $(1.1,1)$, $(1,0.9)$, $(1,1)$, respectively.\\
Open-loop & Optimize all three remaining inputs at pass 1 and retain the sequence without further optimization.\\
Greedy & One-step feedback: at each boundary, optimize the same stage cost for the next pass only. Terminal weighting applies only when predicting pass 4.\\
MPC & Optimize all remaining passes and apply only the first input before remeasuring.\\
\bottomrule
\end{tabularx}
\end{table}
The open-loop comparator separates repeated feedback optimization from initial prediction, while one-step (greedy) feedback isolates the added value of a longer prediction horizon. Here greedy means optimizing for the next pass only, not selecting the next output token. A comparison only against nominal inference would not establish that the additional horizon is responsible for a benefit. The fixed policy uses the same prescribed sequence for every question, although its gain values can differ between passes. This tests whether a simple predetermined adjustment already improves a particular distribution.
\section{Experimental protocol}
\subsection{Separation of development and evaluation}
The experiments are organized as sequential validation stages (Gates). The diagnostics in Gates 01--03 establish the operating environment, nominal recurrence and internal state evolution; they are not independent confirmatory evaluations. Gate 03 uses 300 balanced four-choice questions, 100 in each of arithmetic, elemental factual knowledge and reasoning, with 25 correct labels per answer letter in each category. The original nominal measurements are therefore known for the internal evaluation set. Subsequent controlled experiments use disjoint questions from these 300. Gate 02 uses a separate 18-prompt descriptive diagnostic set. The external evaluation uses ARC-Challenge, the more difficult subset of the AI2 Reasoning Challenge (ARC) benchmark introduced by Clark et al.\ \cite{arc}. It contains school-level science questions intended to test knowledge and reasoning abilities. We select 300 eligible questions from its test split for evaluation without further tuning.

\paragraph{Computational configuration.} Experiments use the \href{https://huggingface.co/ByteDance/Ouro-1.4B/tree/574fa66cb8bf5abdc979642d01cf2b79b16bfab1}{specified Ouro-1.4B checkpoint} and a Tesla T4 GPU with FP16 inference, Python 3.13.18, PyTorch 2.14.1+cu130, Transformers 4.57.6 and Accelerate 1.16.0 (Hugging Face Hub 0.36.2; safetensors 0.8.0). The \href{https://huggingface.co/datasets/allenai/ai2_arc/tree/16644173ab25fa007c815e3204a8b59a4034ba1b}{specified ARC dataset revision} and deterministic sampling procedure are used throughout. The data-splitting and sampling keys are 505 (identification), 50503 (successive adjustments), 60601 (pilot) and 70701 (ARC).

\begin{table*}[!t]
\centering\caption{Development and evaluation stages. Counts exclude separate preliminary implementation tests. The distinct question sets in Gates 04A, 04B, 05C, 06 and 07 internal partition the 300 original questions; Gate 05AB reuses Gate 04B. Gate 07 additionally uses 300 external questions.}
\label{tab:gates}
\small
\begin{tabularx}{\linewidth}{@{}lrrX@{}}
\toprule
Stage & Questions & Cases & Purpose \\ \midrule
01 & -- & -- & Model loading, nominal repeatability, initial generation test.\\
02 & 18 & 18 & Read-only diagnostic trajectories.\\
03 & 300 & 300 & Nominal four-choice trajectories.\\
04A & 12 & -- & Unit-gain equivalence, six branch intervention tests, restoration.\\
04B & 60 & 1500 & Single-pulse sensitivity; training/validation/test data.\\
05AB & 60 & 0 new & Model fit and held-out prediction on Gate 04B histories.\\
05C & 30 & 270 & Further verification under successive scheduled gain adjustments.\\
06 & 60 & 300 & Single-forward-pass control pilot with five policies.\\
07 internal & 138 & 690 & Remaining original questions not used in control development.\\
07 external & 300 & 1500 & Deterministic ARC-Challenge test subset, separate analysis.\\
\bottomrule
\end{tabularx}
\end{table*}

The Gate 04A verification questions are reused only for implementation checks in later stages. Gate 05C uses 30 questions distinct from the 60 used in identification and the 12 architecture-test prompts. Gate 06 uses a further 60 for a pilot and Gate 07 uses all 138 remaining internal prompts, 46 per category. This split avoids control-development reuse, but the internal holdout belongs to the previously examined nominal question bank. Neither it nor ARC should be described as a set of questions demonstrably unseen during base-model training.

The ARC-Challenge test file at the specified revision contains 1172 rows; 1165 satisfy the notebook's four-option eligibility rules and seven are excluded. A deterministic hash ordering of source identifiers with the prespecified sampling key selects 300 eligible questions. Original option order is retained, original labels are mapped to A--D, and the answer cue is \texttt{Answer:}. Four token indices (330, 389, 340, 422) are verified as single-token continuations of the prompt. The model is scored on the four-label readout, not on multi-token answer likelihood, chat generation, or an official ARC leaderboard protocol. The predictor coefficients, gain grid, predetermined comparison sequence and objective remain unchanged, with no further calibration on the external evaluation set. Feedback policies still select their actual gain adjustments online. External and internal results are not pooled. As a numerical consistency check, all 3,486 logged optimization decisions in Gates 06 and 07 were independently reconstructed from the archived numerical records, without rerunning the language model or independently retrieving the ARC test file.

\subsection{Metrics and statistical interpretation}
For $n$ questions and correct-answer index $g_i$ the main metrics are
\begin{align}
 \mathrm{Acc}&=\frac{1}{n}\sum_{i=1}^{n}\mathbf 1\{\arg\max_a q_{4,i,a}=g_i\},\\
 \overline{p}_g&=\frac{1}{n}\sum_{i=1}^{n}q_{4,i,g_i},\\
 \mathrm{NLL}&=-\frac{1}{n}\sum_{i=1}^{n}\log q_{4,i,g_i}.
\end{align}
Full-vocabulary top-one accuracy is also logged, but main comparisons use restricted-choice accuracy. When choice probabilities are exactly tied, the recorded prediction follows the implementation's PyTorch top-two selection; an independent argmax using alphabetical tie-breaking need not return the same label. The archived predicted labels are retained. Proxy Brier score concerns the logistic estimate of binary correctness, not four-choice probability.

Model prediction error is reported as root mean square over features and examples standardized using training feature scales (nRMSE). For gain-effect error, form paired differences between controlled and nominal readouts for the same question and initial history. For observed effect $\Delta z$ and predicted effect $\widehat{\Delta z}$, define
\begin{equation}
 \mathcal S_{\mathrm{effect}}=1-
 \frac{\sum\norm{\Delta z-\widehat{\Delta z}}^2}
 {\sum\norm{\Delta z}^2}.
 \label{eq:skill}
\end{equation}
A zero-effect predictor has skill zero; a negative skill is worse. This isolates ability to predict intervention response from ability to predict large autonomous changes.

For controller comparisons we retain the pairing by question. We report the number of wrong-to-right ($n_{01}$) and right-to-wrong ($n_{10}$) changes relative to the stated comparator; the net accuracy change is $(n_{01}-n_{10})/n$. Confidence intervals use percentile question bootstrap (1000 replications for effect prediction; 2000 for the pilot; 5000 for Gate 07, stratified by category within each evaluation set). The Gate 07 primary comparison is accuracy of MPC versus greedy feedback on ARC. The exact two-sided McNemar test conditions on the discordant count and tests equal probabilities of the two directions of change \cite{mcnemar}. Secondary comparisons and intervals are descriptive without multiplicity adjustment. When few or no pairs differ, an empirical bootstrap can produce a zero or one-sided-at-zero interval: this is not equivalence testing and is not proof of no difference outside the sample. Timing is synchronized instrumented forward-call duration, with online measurement and controller computation included but post-run verification excluded. It is not a production latency or throughput benchmark; Gate 07 randomizes policy order per question.

\section{Results: nominal computation and prediction of gain effects}
\subsection{Repeatability and evolution of the nominal computation}
Gate 01 confirms the four applications of each of the 24 shared layer modules and four boundary-normalization calls. Repeated logits agree exactly in the reported test; the direct final readout differs from the full-model output by a maximum of 0.0078125 in FP16, and the default versus explicit final-pass outputs agree exactly. The initial generation test produces coherent short completions, but is not a generation-quality benchmark.

In the 18-prompt read-only diagnostic (Gate 02), mean full-vocabulary entropy falls from 8.468 to 2.214 nats over four passes. Mean successive KL falls from 1.971 at pass 2 to 0.090 at pass 4; mean relative hidden changes fall from 1.316 to 0.259. Top-one output can still change in the final transition. Thus the model continues to modify its distribution and hidden representation as the recurrent computation proceeds. These trends are descriptive and do not show convergence of the full state or independent observability.

Gate 03 confirms that nominal choice accuracy improves with depth in the original diagnostic question bank (Table~\ref{tab:nominal}). The final-pass accuracy on 300 prompts is 248/300, with particularly marked arithmetic improvements and more limited reasoning improvements. The numbers of wrong-to-right and right-to-wrong transitions at passes 2, 3 and 4 are respectively 111/14, 25/6 and 16/3. Correct predictions can deteriorate even as aggregate accuracy increases. Across the three transitions, there are 23 correct-to-incorrect events (not necessarily 23 distinct questions), consistent with the phenomenon discussed in LoopMTP \cite{loopmtp}. This does not identify the cause of the deterioration. An appropriate control objective should therefore not be treated as simply maximizing computational change.
\begin{table}[!htbp]
\centering\caption{Gate 03 nominal restricted-choice accuracy (percent). All four readouts of each question are scored.}
\label{tab:nominal}
\begin{tabular}{@{}lrrrr@{}}
\toprule
Category & $k=1$ & $k=2$ & $k=3$ & $k=4$\\
\midrule
Arithmetic ($n=100$)&25&66&84&95\\
Facts ($n=100$)&69&99&100&100\\
Reasoning ($n=100$)&25&51&51&53\\
Overall ($n=300$)&39.67&72.00&78.33&82.67\\
\bottomrule
\end{tabular}
\end{table}
\begin{figure*}[!t]
\centering\includegraphics[width=.91\textwidth]{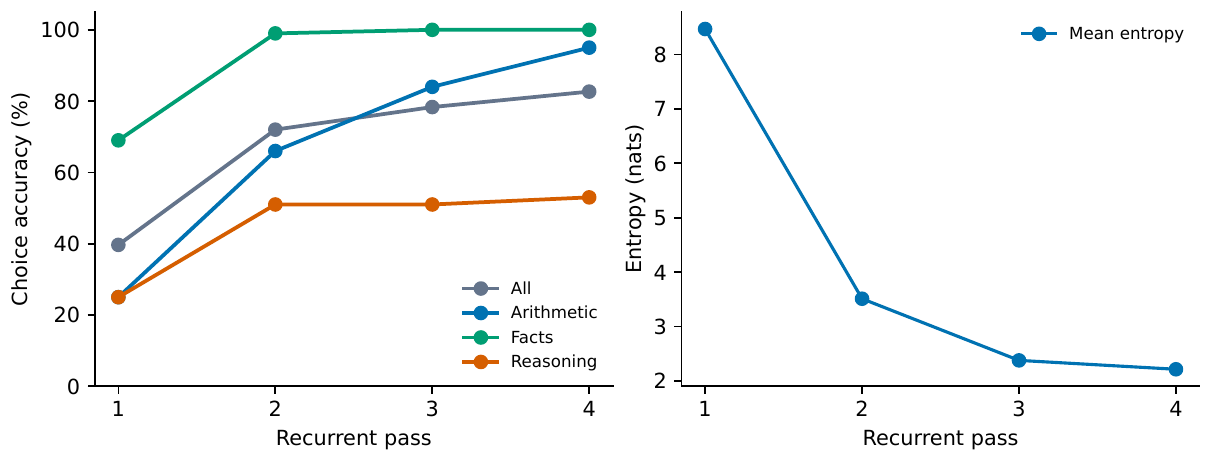}
\caption{Nominal evolution. Left: four-choice accuracy on the 300-question bank (Gate 03). Right: average entropy on the separate 18-prompt diagnostic set (Gate 02). The panels use different samples.}
\end{figure*}

\subsection{Response to gain adjustments and sensitivity analysis}
Gate 04A confirms that unity gains reproduce the nominal computation and that the nominal behavior is exactly restored in the preliminary implementation tests, with 192 branch-hook calls per controlled run ($24\times4\times2$). A ten-percent gain change applied at pass 3 alters hidden and logit readouts at the same pass and at pass 4; the first two are unchanged exactly. Parameter signatures (object identity, storage pointer and version counter) remained unchanged in the tests. This is evidence that the specified computational actuator acts where intended; it is not a cryptographic proof of identical weights or a general controllability theorem.

Gate 04B applies the single-pass pulse design to the 60-question identification dataset. Nominal final accuracy is 46/60. The best reported single configurations reach 48/60; these results are configuration-wise descriptive, not a tuned controller comparison. Mean signed immediate sensitivities of the choice margin to attention gains are $0.173,0.365,0.371$ at passes 2--4, while the corresponding FFN sensitivities are $-0.520,-0.511,-0.445$. The mean entropy sensitivities for attention are $-0.309,-0.424,-0.560$ and for FFN $0.733,0.726,0.820$. These opposite mean trends justify retaining two manipulated variables for the identification experiment, but not a claim that increasing attention always helps. Variation and mixed responses are present. The measurements do not identify a universally beneficial gain, and the local sensitivities may not describe large deviations or different tasks.

\subsection{Prediction of states and gain effects on held-out questions}
\begin{table*}[!t]
\centering\caption{Gate 05AB test error, 12 held-out questions, training-scale normalized RMSE. Recursive terminal predictions start from the indicated measured pass and use no subsequent observations.}
\label{tab:identification}
\small
\begin{tabular}{@{}lrrrr@{}}
\toprule
Predictor & One-step & From 1 & From 2 & From 3\\
\midrule
Persistence &1.9071&3.4803&1.7167&0.4003\\
LTI autonomous &0.5261&0.5770&0.4761&0.4055\\
LTI controlled &0.5211&0.5729&0.4729&0.4031\\
LTV autonomous &0.3954&0.5007&0.4464&0.2688\\
LTV controlled &\textbf{0.3878}&\textbf{0.4931}&\textbf{0.4435}&\textbf{0.2644}\\
\bottomrule
\end{tabular}
\end{table*}
Table~\ref{tab:identification} shows that the depth-specific predictor improves compared to the time-invariant fit. The improvement of the controlled over the autonomous LTV is small in overall state nRMSE. The autonomous predictor can already explain a substantial part of the measured evolution. The small change in aggregate prediction error alone is insufficient to establish the value of input modelling; the paired intervention analysis tests this separately.

For the differences caused by gain adjustments, the LTV controlled fit has positive skill \eqref{eq:skill} of 0.3595 immediately after a pulse and 0.1998 at subsequent readouts, compared with LTI controlled skills 0.3046 and 0.0910. Question-cluster bootstrap 95\% intervals for the LTV values are [0.2672,0.4775] and [0.1128,0.2483]. These describe a modest but measurable predictive capability on the 12 test questions, not a guarantee of prediction fidelity for new gain schedules or prompts.

The separate correctness readout has pooled AUROC 0.9164 on measured test states. At the final readout, the measured-state estimator has AUROC 0.9463, but using LTV controlled recursive predictions from pass 1 reduces this to 0.7790 (LTV autonomous: 0.7813). The predicted terminal mean correctness estimate is 0.8623 compared with empirical accuracy 0.6667 on those histories. This is a material calibration limitation: discrimination across questions is better than accurate prediction of correctness for interventions.

\subsection{Prediction under successive gain adjustments}
Gate 05C evaluates 30 other questions and nine schedules (nominal plus eight multi-pulse schedules drawn from the bounded input set), or 270 forward calls. The previously identified prediction model is used without changing its coefficients. Prediction error from actual measured pass 1 to final pass 4 is 0.5968 for the LTV controlled predictor compared with 0.6077 for the LTV autonomous and 0.6971 for the LTI controlled predictor. The pooled one-step nRMSE is 0.5044 versus 0.5162 for the autonomous LTV.
\begin{figure*}[!t]
\centering\includegraphics[width=.91\textwidth]{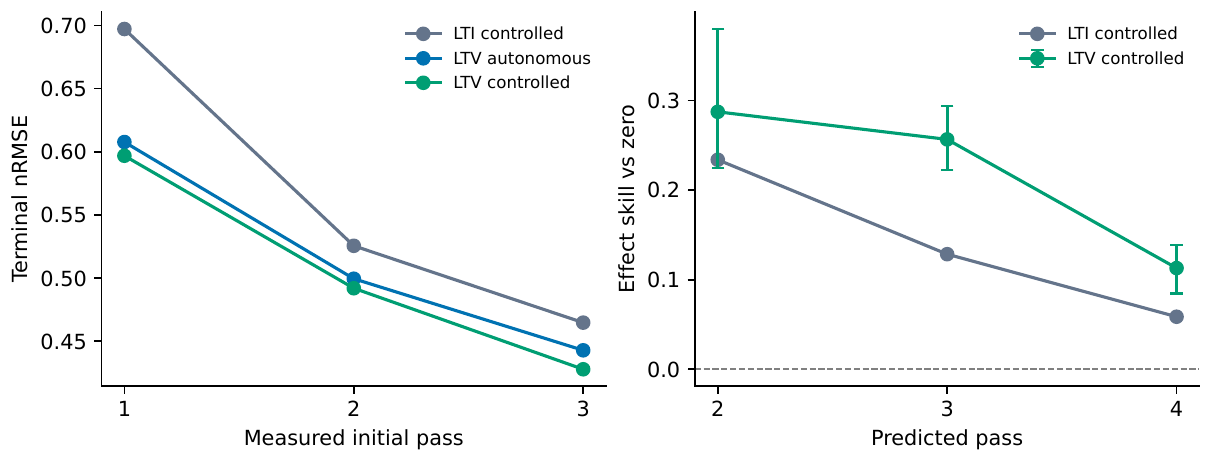}
\caption{Gate 05C: evaluation of the unchanged prediction model under successive gain adjustments. Left: final normalized state error from measured initial pass. Right: skill at predicting changes caused by gain adjustments, with question bootstrap intervals for LTV. The autonomous zero-effect model has skill zero.}
\label{fig:multistep}
\end{figure*}

LTV effect prediction skill is 0.2873, 0.2566 and 0.1129 at readouts 2, 3 and 4. The corresponding 95\% question bootstrap intervals are [0.2244,0.3797], [0.2225,0.2937] and [0.0846,0.1386]. Skill decreases toward the terminal readout, a warning against treating a long prediction horizon as automatically beneficial. Figure~\ref{fig:multistep} shows this degradation distinctly from the modest aggregate prediction-error reduction.

For each gain sequence, the LTV model predicts the final state, from which the correctness estimator calculates an estimated probability of a correct answer. Ranking the nine sequences for each question by this predicted probability yields a mean within-question rank correlation of only 0.0433 with the observed probability assigned to the correct answer and a median of $-0.125$. Selecting the highest predicted proxy increases correct answers from 23/30 to 24/30, but changes mean correct-answer probability by $-0.01724$. The average correlation of the proxy across interventions is therefore weak, despite useful discrimination across questions. This outcome motivates a cautious multi-policy comparison. It is not an MPC experiment and the schedules are not additional independently sampled questions.

\section{Results: feedback control during inference and comparison of controllers}
\subsection{Mechanism validation and pilot results}
Gate 06 confirms on three previously examined verification questions (one per category) that observations at each boundary equal the stored intermediate states and logits exactly, that the fixed and adaptive gains are applied in the intended order, and that replaying each realized adaptive schedule reproduces its states and logits exactly. During evaluation, the nominal first-pass representations are identical across all five policies, and online/offline feature conventions agree to numerical tolerance. The controller decisions occur before the next pass, with no future data or answer key. The 60-question pilot completes 300 forward calls and records 1200 readouts. Parameter signatures remain unchanged. These tests establish operation of the intervention and feedback path, not improved correctness by themselves.

\begin{table*}[!t]
\centering\caption{Gate 06, 60 separate pilot questions. $\Delta p_g$ is mean correct-choice probability change versus nominal, in percentage points (pp). Effort is the mean over questions of $\sum_{r=2}^{4}\|v_r\|_2^2$, not a physical energy.}
\label{tab:pilot}
\small
\begin{tabular}{@{}lrrrrr@{}}
\toprule
Controller & Correct & Acc. (\%) & $\Delta p_g$ (pp) & NLL & Effort\\
\midrule
Nominal&52&86.67&0&0.4306&0\\
Fixed&52&86.67&$-0.325$&0.4315&2.000\\
Open-loop&54&90.00&1.341&0.4051&2.017\\
Greedy&54&90.00&\textbf{2.071}&\textbf{0.3923}&2.217\\
MPC&54&90.00&2.057&0.3925&2.333\\
\bottomrule
\end{tabular}
\end{table*}
As Table~\ref{tab:pilot} shows, nominal accuracy is 86.67\% and all three optimized policies reach 90.00\%. Each corrects four previously incorrect answers and loses two previously correct answers, with identical per-question correctness for the three optimized policies. The MPC--nominal accuracy bootstrap interval is $[-5.00,11.67]$ pp, which is inconclusive. The increase in mean correct-answer probability for MPC is 2.057 pp, with a descriptive 95\% bootstrap interval of [0.522,3.670] pp. Choice NLL falls by about 8.84\%. The net accuracy change comes from the reasoning category (13/20 to 15/20); neither arithmetic nor facts increases in correct count. This is preliminary evidence of useful interventions, but greedy feedback yields essentially the same outcomes and slightly better NLL at lower mean effort.

\subsection{Evaluation without further controller tuning}
Gate 07 uses the same model revision, predictor coefficients, objective, input grid and predetermined comparison sequence as Gate 06, without further tuning. It evaluates 438 questions in two evaluation sets, generating 2190 forward calls and 8760 internal readouts. Instrumented policy timing is collected in deterministic randomized order. The primary comparator and output (greedy, restricted-choice accuracy on ARC) were specified in the notebook before the evaluation.

\begin{table*}[!t]
\centering\caption{Gate 07 accuracy and mean correct-choice probability change relative to nominal. Internal and external evaluation sets are separate.}
\label{tab:final}
\small
\begin{tabular}{@{}lrrrrrr@{}}
\toprule
&\multicolumn{3}{c}{Internal ($n=138$)}&\multicolumn{3}{c}{ARC-Challenge ($n=300$)}\\
\cmidrule(lr){2-4}\cmidrule(l){5-7}
Policy&Correct&Acc. (\%)&$\Delta p_g$ (pp)&Correct&Acc. (\%)&$\Delta p_g$ (pp)\\
\midrule
Nominal&117&84.78&0&245&81.67&0\\
Fixed&121&\textbf{87.68}&0.188&248&\textbf{82.67}&$-0.268$\\
Open-loop&120&86.96&1.618&245&81.67&0.089\\
Greedy&120&86.96&\textbf{1.882}&245&81.67&$-0.392$\\
MPC&120&86.96&1.828&247&82.33&$-0.288$\\
\bottomrule
\end{tabular}
\end{table*}
\begin{figure*}[!t]
\centering\includegraphics[width=.83\textwidth]{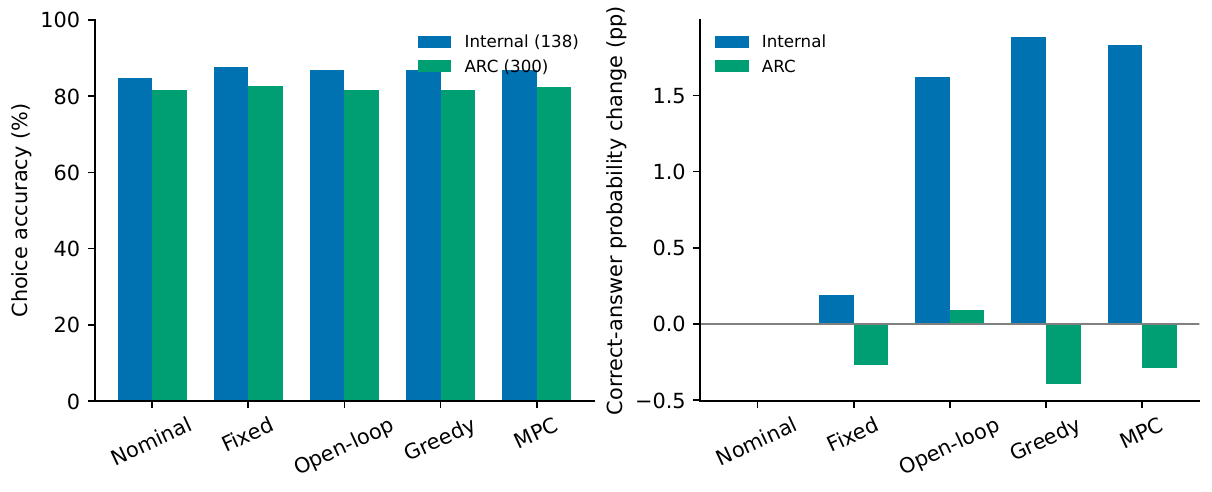}
\caption{Evaluation without further controller tuning (Gate 07). Greedy denotes one-step feedback, and fixed denotes a predetermined gain sequence. The modest internal improvements in correct-answer probability do not reproduce on ARC-Challenge. The fixed policy has the highest observed choice accuracy in both evaluation sets.}
\label{fig:finalresults}
\end{figure*}

The accuracy improvement relative to nominal is $3/138=2.174$ pp internally and $2/300=0.667$ pp externally. On the internal evaluation set the MPC mean correct-choice probability increases by 1.828 pp, with confidence interval [0.937,2.776] pp; on ARC the change is $-0.288$ pp, interval [$-0.886$,0.300] pp. The positive pilot probability trend thus repeats internally but does not transfer reliably to the external task. The predetermined gain sequence achieves the highest observed accuracy in both evaluation sets. The internal nominal-to-MPC NLL decreases from 0.4511 to 0.4155; the corresponding greedy NLL is 0.4144. On ARC-Challenge, the NLL is 0.5190 for nominal inference, 0.5160 for the predetermined gain sequence, 0.5318 for open-loop optimization, 0.5289 for one-step feedback and 0.5276 for MPC. Thus, the reduction in NLL observed on the internal evaluation set is not reproduced by MPC on the external evaluation set.

\begin{table*}[!t]
\centering\caption{Paired MPC comparisons in Gate 07. Accuracy differences and 95\% percentile bootstrap intervals are in percentage points. The primary comparison is marked by $^\dagger$. Positive differences favor MPC. Other tests are descriptive.}
\label{tab:paired}
\small
\begin{tabular}{@{}llrrrrl@{}}
\toprule
Evaluation set & Comparator & $n_{01}$ & $n_{10}$ & $\Delta$ Acc. & Exact $p$ & 95\% CI\\
\midrule
Internal & Nominal &4&1&2.174&0.375&[$-0.725$,5.797]\\
 &Fixed&1&2&$-0.725$&1.000&[$-3.623$,1.449]\\
 &Open-loop&1&1&0&1.000&[$-2.174$,2.174]\\
 &Greedy&0&0&0&1.000&[0,0]\\
\addlinespace
ARC &Nominal&6&4&0.667&0.754&[$-1.333$,2.667]\\
 &Fixed&3&4&$-0.333$&1.000&[$-2.000$,1.333]\\
 &Open-loop&4&2&0.667&0.688&[$-1.000$,2.333]\\
 &Greedy$^\dagger$&2&0&0.667&0.500&[0,1.667]\\
\bottomrule
\end{tabular}
\end{table*}
The primary external comparison is 247/300 for MPC versus 245/300 for greedy; two changes favor MPC and none favor greedy, giving $p=0.50$ by the exact paired test. Its mean correct-choice probability difference is only 0.105 pp, interval [$-0.087$,0.324] pp. The data do not establish superiority of the additional horizon. Internal MPC and greedy have identical correctness outcomes on every question, but a degenerate observed bootstrap interval does not establish equivalence beyond this sample. Table~\ref{tab:paired} reports the other paired outcomes rather than interpreting only favorable totals.

The internal categories further indicate why performance cannot be reduced to a single aggregate accuracy. MPC obtains 44/46 arithmetic, 46/46 factual and 30/46 reasoning answers, versus nominal 43/46, 46/46 and 28/46. Open-loop achieves 31/46 reasoning answers. These differences are small and category-wise descriptive, not evidence that the controller has learned new mathematical or reasoning abilities.

\subsection{Control-sequence updates and computational cost}
\label{sec:replanning}
\begin{table*}[!t]
\centering\caption{Control-sequence updates (replanning). Each opportunity is a decision after the initial plan at pass 1. The updated sequence is compared with the remaining actions from the previous plan.}
\label{tab:replan}
\small
\begin{tabular}{@{}lrrrr@{}}
\toprule
Evaluation set & Opportunities & Plans changed & Next actions changed & Histories\\
\midrule
Pilot (60) &120&28&25 (20.83\%)&11\\
Internal (138)&276&75&62 (22.46\%)&19\\
ARC (300)&600&229&208 (34.67\%)&25\\
\bottomrule
\end{tabular}
\end{table*}
\begin{figure*}[!t]
\centering\includegraphics[width=.68\textwidth]{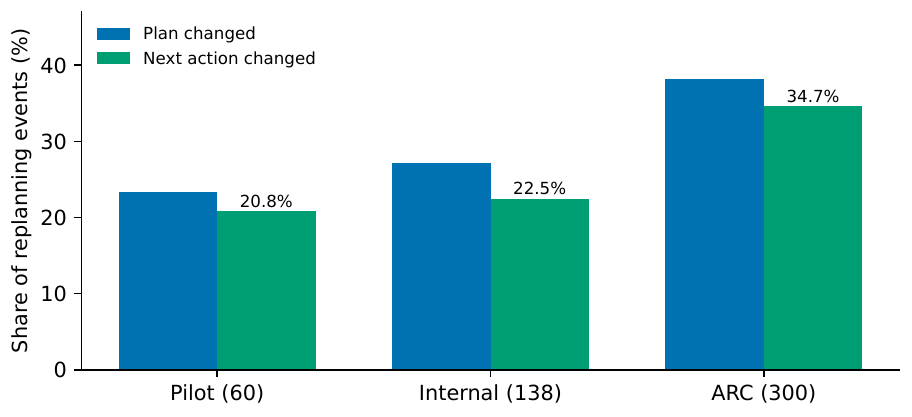}
\caption{Control-sequence updates across the three feedback evaluations. An updated sequence may retain the same next action; only the first action of each sequence is applied.}
\label{fig:replan}
\end{figure*}
For each question the first MPC plan agrees with open-loop optimization. At later boundaries, the controller solves the optimization problem again using new measurements, updating the remaining sequence and often changing the next gain pair (Table~\ref{tab:replan}, Fig.~\ref{fig:replan}). The external evaluation set shows more frequent updates, but not a stronger accuracy improvement. This establishes that the controller is responding to internal evolution and is not simply replaying an initial fixed schedule. It does not demonstrate that the changes reduce a known correctness error.

In the synchronized, instrumented Gate 07 calls, median durations are 139.55/141.57/141.32 ms for open-loop/greedy/MPC internally and 141.76/141.82/142.42 ms externally. These descriptive times include boundary measurements for all policies; they do not establish a speed advantage, production inference overhead, GPU-cycle cost of a solver, or statistically significant timing differences. All five policies retain four recurrent passes. No adaptive early-exit or token-generation efficiency improvement is claimed.
\section{Discussion and limitations}
\subsection{Interpreting the control result}
The principal evidence is structural and experimental. The recurrent decision boundary of the Transformer is verified. Setting both residual gains to unity ($\alpha_r=\beta_r=1$) exactly reproduces the original computation in the tested conditions. Gain adjustments within the prescribed range from 0.9 to 1.1 change the readout at the affected pass and can change subsequent readouts, without affecting preceding passes. A reduced-order predictor captures some of these effects. A feedback optimizer then acts on current measurements, chooses from a finite admissible set, applies the first input and repeats the procedure. These properties distinguish TransLoopMPC from a static intervention and justify its description as discrete MPC. Optimizing the predicted cost is not the same as demonstrating that the measured correctness estimate tracks the reference, nor that true correctness improves. No separate set-point tracking claim is made from the reported task-level statistics.

The task-level result is more limited. An estimator can distinguish difficult and easy questions across a dataset while having little ability to rank actions for the same question. The low within-question rank correlation observed in Gate 05C supports this interpretation: for the same question, the predicted correctness estimates do not reliably rank the nine gain sequences in the same order as the observed probabilities assigned to the correct answer. The identified model's ability to predict differences also degrades toward the last pass. Improving the estimated objective can therefore change an internal signal without reliably correcting the final answer. The LTV model's small advantage over autonomous prediction, the small number of independent identification questions and the overestimated mean probability of correctness at the final pass on the held-out histories all constrain the interpretation. The small action space and four-pass architecture limit the practical degrees of freedom available to the controller. The experiments do not isolate which limitation primarily explains the external performance result. Identifying that mechanism would require a separate study and is not assumed here.

\subsection{Generalization and limitations}
The pilot and internal evaluation suggest changes in the probability assigned to the correct answer within the four-choice distribution that are favorable on average. The external data show no clear reproducible improvement in that probability and no statistically established accuracy benefit over the one-step controller. The high accuracy of the predetermined gain sequence on both final evaluation sets reinforces the need to compare \mbox{MPC} with simpler control strategies. Our conclusion is not that MPC is inherently ineffective in language models, nor that more elaborate prediction necessarily improves them. It is that, for this model, two gain inputs, five measurements, soft surrogate objective and four-pass setting, the empirical added value of the longer horizon is not established.

The observations are restricted to one unchanged pretrained checkpoint, one recurrent architecture and multiple-choice prompts with one answer-token readout. FLT and LoopMTP demonstrate alternative ways to change recurrent propagation and supervision \cite{flt,loopmtp}; these would change the controlled process and could require new identification of the reduced dynamics. They are not evaluated here. The present results neither establish training stability nor justify depth extrapolation. A language model's unrestricted autoregressive generation may require additional state, cache handling, multiple token-level decisions and a different objective. The results do not establish improved free-text reasoning, truthfulness, safety alignment or reliability. ARC may have appeared in pretraining; our holdout is from controller development, not necessarily from pretraining. The original question families are small and structured. The primary comparison on ARC covers a sample of the test split and is not a leaderboard claim.

The reduced-order model is empirical and not shown to be a sufficient realization of the full neural dynamics. There are no formal state observability, controllability, robust feasibility or closed-loop stability guarantees. The finite gain grid always includes the nominal input, but this does not guarantee desired output or state behavior. The input domain is restricted by enumeration of the grid, not by a safety constraint on the hidden state. The prediction residual is not an independently estimated disturbance. The target is a proxy, not a correctness constraint. Finally, the controller needs allowed answer labels in advance, so an objective for open-ended generation would require a new formulation.

\section{Conclusions}
\begin{enumerate}[leftmargin=*]
\item TransLoopMPC implements constrained receding-horizon optimization inside the recurrent computation of a pretrained Transformer. It selects attention and feed-forward residual gains within the prescribed constraints by evaluating all candidate sequences on a finite grid and recalculates the remaining control sequence using new measurements, while preserving the original network parameters. Preliminary implementation tests confirm that control actions are applied at the intended recurrent passes, that unity gains reproduce the original Transformer computation, and that replaying the recorded control sequences reproduces the corresponding internal states and output predictions.
\item An identified LTV model predicts the effects of gain adjustments better than a predictor that assumes the gains have no effect, on held-out data with single and successive gain adjustments. The ability to predict those changes declines toward the last recurrent pass in the successive-intervention experiment, and the estimated probabilities of correctness do not fully agree with observed correctness frequencies. These results highlight the importance of distinguishing improvements in estimated correctness from improvements in actual answer accuracy.
\item The 60-question pilot and 138-question internal evaluation show modest changes favorable to MPC versus nominal inference. On the separate sample of 300 ARC-Challenge questions, the improvement over one-step feedback is two correct answers ($p=0.50$). The predetermined gain sequence achieves the highest observed accuracy on both final evaluation sets, and the internal improvement in correct-answer probability is not reproduced externally.
\item During the ARC-Challenge evaluation, the MPC controller changed the next control action specified by its previous plan on 208 of 600 occasions. This confirms that the controller uses new measurements to revise its decisions as recurrent computation progresses. The experiments demonstrate the operation of predictive feedback inside a Transformer, while identifying limitations in the prediction model and the estimated correctness objective. They do not establish a general improvement in language-model reasoning.
\end{enumerate}
\section*{Code and data availability}
The experimental code, numerical results and reproduction instructions will be made available at \url{https://github.com/AthanasiosZeris/TransLoopMPC} following final submission of the manuscript.

\end{document}